\documentclass[aps,prx,reprint,superscriptaddress,longbibliography,nofootinbib,floatfix]{revtex4-2}

\usepackage[T1]{fontenc}
\usepackage{amsmath,amssymb,amsthm,mathtools,bm}
\usepackage{graphicx,booktabs}
\usepackage[ruled,linesnumbered,noend]{algorithm2e}
\SetAlgoNlRelativeSize{-1}\DontPrintSemicolon\SetKwComment{tcp}{$\triangleright$\ }{}
\usepackage{xcolor}
\usepackage{tikz}
\usetikzlibrary{calc,arrows.meta,positioning,shapes.geometric}
\usepackage[most]{tcolorbox}
\usepackage{xurl}
\usepackage{enumitem}
\usepackage[colorlinks=true,linkcolor=blue!50!black,citecolor=blue!50!black,urlcolor=blue!50!black]{hyperref}
\newtheorem{proposition}{Proposition}

\theoremstyle{definition}

\theoremstyle{remark}

\theoremstyle{plain}
\newcommand{\restatedname}{}
\newtheorem*{restatedthm}{\restatedname}

\newcommand{\ket}[1]{\lvert #1\rangle}
\newcommand{\SDEM}{\mathcal{S}_{\mathrm{DEM}}}

\begin{document}

\title{FEED: free energy estimator for decoding qLDPC codes under circuit-level noise}

\author{Mingxin He}
\affiliation{Chen-Ning Yang Institute for Advanced Study, Tsinghua University, Beijing 100084, China}
\affiliation{Beijing Key Laboratory of Cold Atom Quantum Computation, Tsinghua University, Beijing 100084, China}
\affiliation{Qosmos Technology (Beijing) Co., Ltd, Beijing 100176, China}
\author{Yingfei Gu}
\affiliation{Chen-Ning Yang Institute for Advanced Study, Tsinghua University, Beijing 100084, China}
\affiliation{Beijing Key Laboratory of Cold Atom Quantum Computation, Tsinghua University, Beijing 100084, China}
\author{Chao Xu}
\email[Corresponding author: ]{xu-chao@tsinghua.edu.cn}
\affiliation{Chen-Ning Yang Institute for Advanced Study, Tsinghua University, Beijing 100084, China}
\affiliation{Beijing Key Laboratory of Cold Atom Quantum Computation, Tsinghua University, Beijing 100084, China}

\begin{abstract}
Practical quantum error correction relies on efficient decoding, which infers the logical class of the faults from the observed syndrome.
An optimal decoder sums the probabilities of exponentially many fault configurations in each class, which is prohibitively expensive.
In the language of statistical mechanics, these configurations form an energy landscape for each class, and optimal decoding picks the class of lowest free energy.
In this work, we introduce the free energy estimator for decoding (FEED), which extends existing decoders with an efficient estimate of these free energies.
At practical physical error rates $p$ of a few tenths of a percent, the statistical-mechanics model is at low temperature, since its effective temperature $T_{\mathrm{eff}} = 1/\ln[(1-p)/p]$ is small compared with the energy of one fault.
FEED exploits this to approximate the free energy of a class by the energy of its dominant saddle point, the lowest configuration, together with the entropy of its low-lying fluctuations.
To reach the saddle point, we develop a greedy descent that lowers fault configurations to the bottoms of their energy valleys by local moves within the logical class.
We then explore the low-lying configurations around the saddle point and sum over them to obtain the entropy.
As a concrete application, we run FEED on the fault configurations proposed by belief propagation with ordered-statistics decoding (BP-OSD), restarted with perturbed priors, and obtain a practical decoder that we call \emph{perturbed BP-FEED}.
On the $[[144,12,12]]$ and $[[288,12,18]]$ bivariate bicycle codes under circuit-level noise, its logical error rate is lower than the best of BP-OSD, Relay-BP and Tesseract by a factor of 1.4 to more than ten, and it decodes faster than all three.
On the $[[144,12,12]]$ code, it also reaches a logical error rate 4.3 to 9.2 times lower than the neural decoder Cascade.
\end{abstract}

\maketitle

\section{Introduction and main idea}
\label{sec:intro}
Quantum error correction is indispensable for fault-tolerant quantum computation~\cite{Shor1996}.
It relies on a decoder that is accurate, and fast enough to keep up with the hardware~\cite{Terhal2015}.
For the surface code~\cite{Kitaev2003}, matching decoders~\cite{Dennis2002} meet this demand.
Quantum low-density parity-check (qLDPC) codes~\cite{Breuckmann2021} offer a more efficient route to quantum memory, but they are harder to decode.

An optimal decoder picks the most probable logical class given the syndrome.
The probability of a class sums over exponentially many fault configurations, which differ by stabilizers, and computing it is \#P-hard in general~\cite{Iyer2015}.
This sum is the partition function of a statistical-mechanics model~\cite{Chubb2021}.
For the surface code under bit-flip noise, this is the random-bond Ising model~\cite{Dennis2002}.
In general, the model has one spin for each stabilizer generator, and flipping a spin applies that stabilizer and moves to another configuration of the same class.
The Boltzmann weight of each configuration is its probability.
Each logical class thus has a free energy, and optimal decoding picks the class of lowest free energy.

Circuit-level noise calls for a finer model.
Faults can now occur at every gate and measurement and spread through later gates, so a configuration must record where and when each of them occurs.
The detector error model (DEM) does this~\cite{Gidney2021}.
It lists $n$ independent fault mechanisms with probabilities $p_j$.
Its detector matrix $D$ and observable matrix $O$ record which detectors each mechanism triggers and which logical observables it flips.
A fault configuration $e\in\mathbb{F}_2^{n}$ produces the syndrome $s=De$, and its logical class is labeled by $Oe$.

\begin{figure}[t]
\centering
\includegraphics{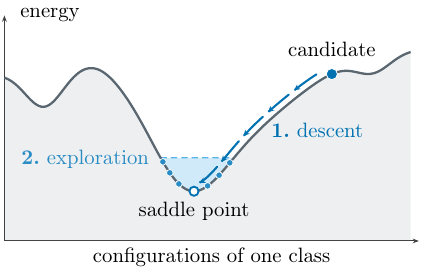}
\caption{The two steps of FEED on a schematic energy landscape of one logical class.
(1) A candidate from an existing decoder, such as BP-OSD, descends by local moves (arrows) to the bottom of its valley, a saddle point.
(2) The low-lying configurations (dots) within an energy window above the saddle point (shaded) are explored and summed over to give the local entropy.}
\label{fig:landscape}
\end{figure}

Two fault configurations give the same syndrome and the same logical class exactly when they differ by a \emph{DEM stabilizer}, that is, an element of
\begin{equation}
  \SDEM=\ker D\cap\ker O ,
  \label{eq:SDEM}
\end{equation}
so each logical class is a coset $e_\ell+\SDEM$ of $2^{\dim\SDEM}$ configurations.
DEM stabilizers have appeared as homologically trivial cycles~\cite{Dennis2002} and as elements of a gauge group for Clifford circuits~\cite{Bacon2017}.
For $Z$-basis memory experiments of CSS codes, we prove that the DEM stabilizers of weight three span $\SDEM$ (Proposition~\ref{prop:span}).
Flipping a DEM stabilizer of low weight changes a few faults close to each other in spacetime, and we call it a \emph{local move}.
Local moves thus connect all configurations of a logical class; the steps in Fig.~\ref{fig:landscape} are moves of this kind.

For independent fault mechanisms, the probability of a configuration $e$ is
\begin{equation}
  P(e)=\prod_{j=1}^{n}p_j^{e_j}(1-p_j)^{1-e_j}\propto\exp\Big(-\sum_{j=1}^{n}\frac{e_j}{T_j}\Big),
  \label{eq:Pe}
\end{equation}
where $T_j=1/\ln[(1-p_j)/p_j]$ is the local temperature of mechanism $j$.
With a single effective temperature $T_{\mathrm{eff}}$, we write
\begin{equation}
  P(e)\propto\exp[-\mathcal{E}(e)/T_{\mathrm{eff}}] , \quad \mathcal{E}(e)=\sum_{j=1}^{n}\frac{T_{\mathrm{eff}}}{T_j}\,e_j .
  \label{eq:energy}
\end{equation}
Here $T_{\mathrm{eff}}=1/\ln[(1-p)/p]$ is set by the physical error rate $p$ and falls as $p$ decreases.
Each fault adds $T_{\mathrm{eff}}/T_j$ to the energy, a number of order one, so $\mathcal{E}(e)$ roughly counts the faults in $e$.
The probability of class $\ell$ is then proportional to the partition function $Z_\ell$~\cite{Chubb2021,Pryadko2020}, with free energy $F_\ell$,
\begin{equation}
  Z_\ell=\sum_{e\in e_\ell+\SDEM} \exp[-\mathcal{E}(e)/T_{\mathrm{eff}}] , \quad F_\ell=-T_{\mathrm{eff}}\ln Z_\ell .
  \label{eq:Z}
\end{equation}
For instance, on the $[[144,12,12]]$ code at a physical error rate of $0.3\%$, the local temperatures lie between about 0.14 and 0.22, around $T_{\mathrm{eff}}\approx0.17$, and the contributions $T_{\mathrm{eff}}/T_j$ between about 0.8 and 1.2, so the model is effectively at low temperature.

Exact optimal decoding of the $[[144,12,12]]$ code has been carried out for bit-flip noise without measurement errors~\cite{Xu2026}.
Under circuit-level noise, the free energies have been estimated by pruned dynamic programming~\cite{Leverrier2026} and by Monte Carlo sampling~\cite{Aitchison2025,Krishnamoorthy2026}, in which a Markov chain explores each class by flipping DEM stabilizers at random.
At low temperature, however, the chain tends to freeze and samples inefficiently~\cite{Hammar2022}.

Our free energy estimator for decoding (FEED) instead takes advantage of the low temperature, where the saddle-point approximation is justified.
For a given syndrome, the energy $\mathcal{E}(e)$ forms a landscape over the configurations of each class, with valleys separated by barriers, and FEED explores it by local moves (Fig.~\ref{fig:landscape}).
First, a greedy descent takes the fault configurations proposed by an existing decoder, called candidates, and flips DEM stabilizers while this lowers the energy, sliding each candidate down to the bottom of its valley.
Besides the DEM stabilizers of weight three, it flips those of weight four, which let it jump over some barriers in a single downhill step.
The lowest bottom reached in a class stands in for its lowest configuration, the dominant saddle point.
Second, the same moves explore the low-lying configurations of the class within an energy window above the saddle point, and summing over them gives a local entropy.
The free energy of a class thus combines the depth of its valleys with their width.

FEED needs only the DEM and a list of candidates, so it can follow any decoder that proposes many candidates quickly, which we call a generator.
Examples are belief propagation (BP) followed by ordered-statistics decoding (OSD), called BP-OSD~\cite{MacKay2004,Fossorier1995,Panteleev2021,Roffe2020}, and Relay-BP~\cite{Muller2025}.
Applied to BP-OSD restarted with randomly perturbed priors, FEED gives a decoder that we call \emph{perturbed BP-FEED}.
On the $[[144,12,12]]$ and $[[288,12,18]]$ bivariate bicycle codes under circuit-level noise, perturbed BP-FEED reaches a logical error rate lower than the best of BP-OSD, Relay-BP and Tesseract~\cite{Beni2025} by a factor of 1.4 to more than ten, and it decodes faster than all three.
On the gross code, it also reaches a logical error rate 4.3 to 9.2 times lower than the neural decoder Cascade~\cite{Gu2026}.

Section~\ref{sec:estimator} develops the search for the saddle point and the sum over local fluctuations around it and combines them into FEED.
Section~\ref{sec:results} presents perturbed BP-FEED, compares it with other decoders, and tests FEED on other generators.
Section~\ref{sec:discussion} summarizes the guiding principle and discusses the scope and limits of FEED.

\begin{figure}[b]
\centering
\includegraphics{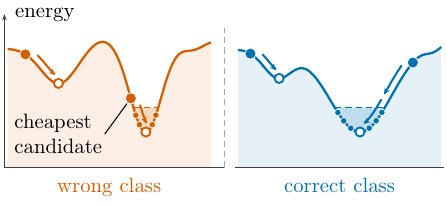}
\caption{How FEED corrects a misjudged failure.
The curves are the energy landscapes of two logical classes for the same syndrome, on a common energy scale; filled dots are the candidates of a generator such as BP-OSD.
The cheapest candidate lies in the wrong class, so keeping it gives a logical error, although the correct class also has candidates, higher on their slopes.
FEED lowers every candidate to the bottom of its valley (arrows, open dots) and sums over the low-lying configurations within an energy window (shaded, small dots).
The lowest bottoms of the two classes are equally deep, but the wider valley gives the correct class a larger local entropy and hence the lower free energy.}
\label{fig:misjudged}
\end{figure}

\section{Free energy estimator for decoding}
\label{sec:estimator}

FEED takes as input the DEM and, for a given syndrome $s$, a list of candidates from a generator, that is, fault configurations $e$ with $De=s$.
The candidates may lie in several classes.

Decoders such as BP-OSD and Relay-BP keep their candidate of lowest energy $\mathcal{E}(e)$, which we call the cheapest.
Keeping it can give a wrong logical class even when another candidate lies in the correct class (Fig.~\ref{fig:misjudged}), because optimal decoding compares classes by free energy, not by candidates' energy.
We call such cases misjudged failures.
They have two causes.
A candidate may lie high on the slope of its valley, so its energy does not show how deep the valley is.
Even at the bottom, the energy alone ignores the entropy, which measures how wide the valley is.

FEED estimates the free energy $F_\ell$ of Eq.~\eqref{eq:Z} for each class that contains a candidate, and selects the class of lowest estimate.
The estimate takes two steps, one for each cause.
First, we lower each candidate to the bottom of its valley by local moves, and take the lowest energy reached in class $\ell$ as its saddle-point energy $E_\ell$, which measures the depth of the valley (Sec.~\ref{sec:energy}).
Second, we sum over the low-lying configurations of the class, which gives a local entropy $S_\ell$, a measure of the width (Sec.~\ref{sec:entropy}).
The estimate is
\begin{equation}
  F_\ell\approx E_\ell-T_{\mathrm{eff}}S_\ell .
  \label{eq:Fest}
\end{equation}

To show what each step contributes, we quote numbers throughout this section for one example, the $[[144,12,12]]$ code, known as the gross code~\cite{Bravyi2024}, at a physical error rate $p=0.3\%$ with candidates from the perturbed BP generator.
The noise model and the generator are described in Sec.~\ref{sec:results}.

\subsection{Saddle-point energy from a greedy descent}
\label{sec:energy}

To bring a candidate to the lowest configuration of its class $\ell$, the dominant saddle point, it suffices to flip minimal DEM stabilizers, those that contain no smaller DEM stabilizer, known in coding theory as the minimal vectors of $\SDEM$.
Indeed, if a configuration $e$ has a lower one $e'$ in its class, then $e+e'$ is a DEM stabilizer, which splits into minimal DEM stabilizers with disjoint supports, as for binary linear codes~\cite[Lemma~2.1]{Ashikhmin1998}.
Since their supports are disjoint, the energy changes of flipping them add up to $\mathcal{E}(e')-\mathcal{E}(e)<0$, so at least one of them lowers the energy of $e$.
A greedy descent over all minimal DEM stabilizers, flipping one at a time as long as this lowers the energy, thus always reaches the lowest configuration~\cite{Hwang1979}, \cite[Lemma~4.4]{Ashikhmin1998}.

\begin{figure}[t]
\centering
\includegraphics[width=\columnwidth]{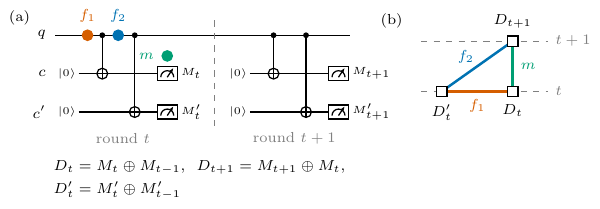}
\caption{A minimal DEM stabilizer of weight three.
(a) A fault on data qubit $q$ before ($f_1$) and after ($f_2$) its gate with check $c$, and a measurement error $m$ of $c$; $c'$ is another check of $q$.
(b) Each fault is an edge between the two detectors it triggers; removing any edge leaves a triggered detector.}
\label{fig:minimal}
\end{figure}

Minimal DEM stabilizers are far too many to list, so we start from the lightest ones, the set $\SDEM^{(3)}$ of those of weight three.
They arise at the CNOTs of the syndrome extraction~\cite{Bacon2017,Pryadko2020}, where an error before the gate is equivalent to the errors it becomes after it.
In Fig.~\ref{fig:minimal}, for example, the fault $f_1$ before a CNOT triggers the same detectors as the fault $f_2$ after it together with the measurement error $m$, so the three form a minimal DEM stabilizer if they flip no logical observable.
These lightest DEM stabilizers already span $\SDEM$, as we prove in Appendix~\ref{app:span}.
\begin{proposition}\label{prop:span}
Consider a $Z$-basis memory experiment of a CSS code~\cite{Calderbank1996,Steane1996PRL} that measures each check by CNOTs with its own ancilla, with two-qubit depolarizing noise after every CNOT, single-qubit depolarizing noise on idle qubits, and flips of ancilla preparations and measurements in the noisy cycles.
For the DEM with the detectors of all $Z$ checks and all logical $Z$ observables, the set $\SDEM^{(3)}$ spans $\SDEM$.
\end{proposition}
Flipping elements of $\SDEM^{(3)}$ thus connects all configurations of a class.

\begin{figure}[b]
\centering
\includegraphics[width=\columnwidth]{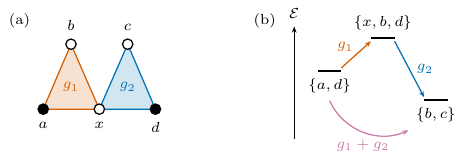}
\caption{An energy barrier.
(a) Weight-three DEM stabilizers $g_1$ and $g_2$ share the fault $x$; filled: the configuration $\{a,d\}$.
(b) From $\{a,d\}$, flipping $g_1$ goes uphill, while flipping $g_1+g_2$ reaches $\{b,c\}$ in one step.}
\label{fig:barrier}
\end{figure}

Connectivity does not guarantee a downhill path, however.
With moves of weight three alone, the greedy descent may get stuck at a local minimum, separated from the lowest configuration by an energy barrier.
Figure~\ref{fig:barrier}(a) shows the simplest barrier, formed by two DEM stabilizers $g_1=\{a,b,x\}$ and $g_2=\{c,d,x\}$ of $\SDEM^{(3)}$ that share one fault $x$.
From the fault configuration $\{a,d\}$, flipping $g_1$ gives $\{x,b,d\}$ and raises the energy, while flipping $g_1+g_2\in\SDEM^{(4)}$, a minimal DEM stabilizer of weight four, gives $\{b,c\}$ and can lower it [Fig.~\ref{fig:barrier}(b)].
A greedy descent over weight-three DEM stabilizers alone thus stays at $\{a,d\}$, even when $\{b,c\}$ lies lower.
The proposition concerns reach, whereas the barrier comes from the greedy rule, which never takes an uphill step and therefore cannot make the moves $g_1$ and $g_2$ one after the other.
Rather than give up the greedy rule, we add the combined move $g_1+g_2$ to the set of moves, so that the descent can cross the barrier in a single downhill step.

Heavier minimal DEM stabilizers bring more candidates to the lowest configuration of their class, but their number, and with it the cost of the greedy descent, grows quickly with weight.
Our example has 8640 of weight three and 40104 of weight four.
Meanwhile, the gain shrinks (Table~\ref{tab:ablation}).
The greedy descent over $\SDEM^{(3)}$ removes 20\% of the failures, and adding $\SDEM^{(4)}$ removes a further 6\% of those that remain.
Adding $\SDEM^{(5)}$ would remove only another 3\%, at 4\% more decoding time.
We therefore keep $\SDEM^{(3)}$ and $\SDEM^{(4)}$.

\subsection{Local entropy from low-lying configurations}
\label{sec:entropy}

The saddle-point energy $E_\ell$ accounts only for the lowest configuration of a class, whereas the partition function $Z_\ell$ sums over all of them.
We therefore add the fluctuations, summing over the low-lying configurations $\mathcal{V}_\ell$ of the class, those within an energy window above $E_\ell$ that local moves reach from its saddle points.
Restricting the sum in Eq.~\eqref{eq:Z} to $\mathcal{V}_\ell$ and factoring out the saddle point gives Eq.~\eqref{eq:Fest} with the local entropy
\begin{equation}
  S_\ell=\ln\sum_{e\in\mathcal{V}_\ell} \exp\{-[\mathcal{E}(e)-E_\ell]/T_{\mathrm{eff}}\} .
  \label{eq:Floc}
\end{equation}
Since every term of the sum is positive, the restricted sum underestimates $Z_\ell$, so $E_\ell-T_{\mathrm{eff}}S_\ell$ is an upper bound on $F_\ell$, which tightens as the window grows.

We find the configurations of $\mathcal{V}_\ell$ by a best-first search, in which we repeatedly take the lowest configuration not yet expanded, flip each local move that shares a fault with it, and keep every new configuration within the window, counting each only once.
In our example, this second step removes a further 9\% of the failures that remain, with no measurable change in the decoding time (Table~\ref{tab:ablation}).

\subsection{The FEED algorithm}
\label{sec:feed}

Algorithm~\ref{alg:feed} combines the two steps into FEED.
If, after the greedy descent, the saddle-point energy $E_\ell$ of one class lies below those of all others by more than $\Delta$, the local entropy is unlikely to change the decision, and FEED returns the saddle point of that class at once.
Otherwise, it computes the local entropy of every class whose $E_\ell$ lies within $E_{\rm cut}$ of the lowest one, and returns the saddle point of the class with the lowest estimate in Eq.~\eqref{eq:Fest}.
Appendix~\ref{app:thresholds} gives the values of $\Delta$ and $E_{\rm cut}$.

\begin{algorithm}[t]
\caption{FEED}
\label{alg:feed}
\KwIn{DEM $(D,O,\{p_j\})$, candidates $C$ with the same syndrome}
\KwOut{a configuration $e$ with this syndrome}
lower every candidate by the greedy descent\;
\lIf{one class leads all others by more than $\Delta$}{\Return its saddle point}
recombine the candidates\;
\ForEach{class $\ell$ with $E_\ell$ within $E_{\rm cut}$ of the lowest}{
  find its saddle point and $S_\ell$ by exploring $\mathcal{V}_\ell$\;
}
\Return the saddle point of $\arg\min_\ell\,(E_\ell-T_{\mathrm{eff}}S_\ell)$\;
\end{algorithm}

Between the two steps, FEED also recombines the candidates.
Two candidates $e$ and $e'$ with the same syndrome differ by $\delta=e+e'$, which triggers no detector.
Splitting $\delta$ into fragments with disjoint supports, each joining the faults that trigger a common detector, as in matching synthesis~\cite{Jones2024}, gives
\begin{equation*}
  \delta=\sum_{i\in I}\delta_i , \qquad D\delta_i=0 .
\end{equation*}
Adding any set of fragments to $e$ therefore keeps the syndrome.
Recombination adds those that lower the energy,
\begin{equation*}
  e\mapsto e+\sum_{i\in J}\delta_i , \qquad J=\{i\in I:\mathcal{E}(e+\delta_i)<\mathcal{E}(e)\} ,
\end{equation*}
which gives the lowest configuration that differs from $e$ by a sum of fragments.
The result is then lowered by the greedy descent.
Since $O\delta_i$ need not vanish, recombination can reach a class that neither $e$ nor $e'$ lies in.

We now return to the misjudged failures of Fig.~\ref{fig:misjudged} and count how many each step of FEED corrects (Table~\ref{tab:ablation}).
Together, the steps lower the number of failures on $6\times10^{6}$ samples from 1370 to 936.
The descent to the saddle point brings most of this gain, as expected at low temperature, where the energy dominates the free energy.
The misjudged failures fall from 1081 to 631, whereas all other failures, in which the correct class is missing from the candidates, hardly change (289 and 305).
FEED thus corrects the failures it is designed for, and the rest is up to the generator.

\begin{table}[t]
\caption{Steps of FEED added one at a time, on $6\times10^{6}$ samples of the gross code at $p=0.3\%$:
(a) the cheapest candidate of the generator, without the greedy descent;
(b) greedy descent over $\SDEM^{(3)}$;
(c) greedy descent over $\SDEM^{(3)}$ and $\SDEM^{(4)}$;
(c$'$) greedy descent over $\SDEM^{(3)}$, $\SDEM^{(4)}$ and $\SDEM^{(5)}$;
(d) (c) followed by the exploration and the local entropy, which is FEED.
Misjudged: the generator proposes a candidate in the correct class, but the decoder picks another class.
$p_L$: logical error rate per syndrome cycle and logical qubit.
Time: mean decoding time per syndrome cycle.}
\label{tab:ablation}
\begin{ruledtabular}
\begin{tabular}{lrrrr}
 & Failures & Misjudged & $p_L$ ($10^{-6}$) & Time (ms) \\
\hline
(a) & 1370 & 1081 & 1.59 & 0.147 \\
(b) & 1100 & 800 & 1.27 & 0.142 \\
(c) & 1033 & 728 & 1.20 & 0.142 \\
(c$'$) & 1001 & 696 & 1.16 & 0.148 \\
(d) & 936 & 631 & 1.08 & 0.142 \\
\end{tabular}
\end{ruledtabular}
\end{table}

\begin{figure*}
\centering
\includegraphics[width=\textwidth]{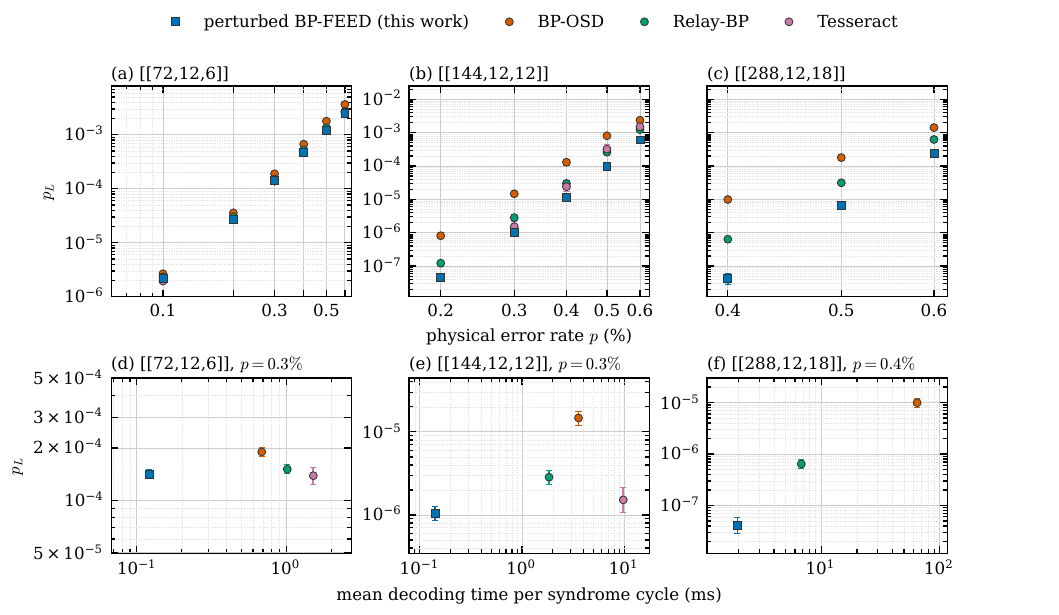}
\caption{Logical error rate $p_L$ per syndrome cycle and logical qubit of perturbed BP-FEED and three other decoders on bivariate bicycle codes~\cite{Bravyi2024}, against (a)--(c) the physical error rate $p$ and (d)--(f) the mean decoding time per syndrome cycle at one value of $p$.
$Z$-basis memory experiments with the circuit-level noise of Ref.~\cite{Bravyi2024}, over as many noisy syndrome cycles as the code distance.
Tesseract is not shown on the $[[288,12,18]]$ code or on the gross code at $p=0.2\%$ due to its low sampling efficiency.}
\label{fig:compare}
\end{figure*}

\section{Implementation and performance}
\label{sec:results}

FEED needs a generator that proposes candidates.
BP-OSD restarted with perturbed priors is a suitable one, and gives perturbed BP-FEED (Sec.~\ref{sec:decoder}).
On the two larger codes we study, this decoder has the lowest logical error rate of the decoders we compare and decodes faster than BP-OSD, Relay-BP and Tesseract (Sec.~\ref{sec:compare}).
FEED improves every generator we tested, as we show in Sec.~\ref{sec:othergen}.

\subsection{Perturbed BP-FEED}
\label{sec:decoder}

A class without candidates cannot be chosen, so the generator must cover the competitive classes at low cost.
To this end, we run BP-OSD up to $R$ times with randomly perturbed priors~\cite{Poulin2008,Shutty2026}, so that its candidates land in different valleys, often of different classes.
As soon as BP converges in a run, its output is returned; otherwise, each run lowers its $M$ cheapest OSD candidates by the greedy descent and adds them to the list for FEED.
Each run votes for the class of its lowest saddle point, and the runs stop once the class of the lowest saddle point so far has $v$ votes.
We call this generator perturbed BP, and the decoder that runs FEED on its candidates perturbed BP-FEED (Algorithm~\ref{alg:decoder}); Appendix~\ref{app:thresholds} lists the settings of both algorithms.

\begin{algorithm}[t]
\caption{Perturbed BP-FEED}
\label{alg:decoder}
\KwIn{DEM $(D,O,\{p_j\})$, syndrome $s$}
\KwOut{a configuration $e$ with $De=s$}
$C\leftarrow\emptyset$\;
\For{run $r=1,\dots,R$}{
  run serial min-sum BP, with randomly perturbed priors if $r>1$\;
  \lIf{BP converges}{\Return its output}
  run OSD; lower its $M$ cheapest candidates by the greedy descent and add them to $C$\;
  \lIf{the class of the lowest saddle point in $C$ has $v$ votes}{\textbf{break}}
}
\Return the output of FEED (Algorithm~\ref{alg:feed}) on $C$\;
\end{algorithm}

\subsection{Performance}
\label{sec:compare}

We compare perturbed BP-FEED with BP-OSD, Relay-BP and Tesseract (Fig.~\ref{fig:compare}).
All decoders use the same DEM, with the detectors of the $Z$ checks, and decode samples from the same sequence.
The samples come from $Z$-basis memory experiments of three bivariate bicycle codes with the circuit-level noise of Ref.~\cite{Bravyi2024}, over $N$ noisy syndrome cycles, with $N$ the code distance.
A decoder fails, with probability $P_L$, if any logical observable is wrong at the end.
We report the logical error rate per syndrome cycle and logical qubit, $p_L=1-(1-P_L)^{1/(kN)}$, with $k=12$ for all three codes.
We time the decoders one at a time on one core of an AMD Ryzen 9 9950X.
Appendix~\ref{app:baselines} gives the settings of the other decoders and the numbers of samples.

On the two larger codes, perturbed BP-FEED has the lowest logical error rate of the decoders we compare [Fig.~\ref{fig:compare}(b) and \ref{fig:compare}(c)].
Its $p_L$ is lower than that of the best other decoder by a factor of 1.4 to 2.7 on the gross code and of 2.7 to more than ten on the $[[288,12,18]]$ code.

Perturbed BP-FEED is also the fastest decoder on all three codes [Fig.~\ref{fig:compare}(d)--(f)], 3.5 to 13 times faster than the next fastest on the two larger codes.\footnote{We time BP-OSD with the official release of ldpc 2.4.1.
We also optimized this package without changing its corrections, and used the optimized build to sample the logical error rates.
It is 2.1 to 3.7 times faster than the release, and perturbed BP-FEED is still 2.7 to 8.8 times faster than the optimized build.} 
It is both fast and accurate because FEED needs only candidates with the right syndrome, spread over the classes, not candidates of low energy, and leaves the decoding to the greedy descent and the local entropy, which add little time.
The generator can therefore stop BP after at most 25 iterations, where BP-OSD runs up to $10^4$.

\begin{figure}[t]
\centering
\includegraphics[width=\columnwidth]{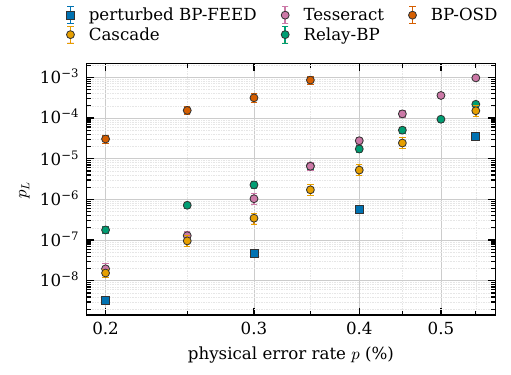}
\caption{Logical error rate $p_L$ per syndrome cycle and logical qubit on the gross code, for perturbed BP-FEED on the full DEM of the circuits that Cascade uses, and for Cascade, BP-OSD, Relay-BP and Tesseract as reported in Ref.~\cite{Gu2026}.}
\label{fig:cascade}
\end{figure}

We also compare with the neural decoder Cascade on the gross code, using the logical error rates that Ref.~\cite{Gu2026} reports for it and for BP-OSD, Relay-BP and Tesseract (Fig.~\ref{fig:cascade}).
We decode the circuits that Cascade uses~\cite{Muller2025code,Bhardwaj2026} with the full DEM, which contains both $X$ and $Z$ detectors.\footnote{We ran BP-OSD with the settings of Ref.~\cite{Gu2026}, product-sum BP for at most 30 iterations and a combination sweep of order 60, on these circuits at $p=0.3\%$.
On the full DEM it gives $p_L=2.9\times10^{-4}$, with a 95\% interval from $2.4\times10^{-4}$ to $3.5\times10^{-4}$, consistent with the $3.2\times10^{-4}$ reported there;
on the DEM of the $Z$ detectors alone it gives $2.0\times10^{-5}$, 16 times lower than reported.}
The $p_L$ of perturbed BP-FEED is 4.3 to 9.2 times lower than that of Cascade at each $p$ we sample.
We do not compare decoding times, since Cascade runs on a GPU.

\begin{figure}[t]
\centering
\includegraphics[width=\columnwidth]{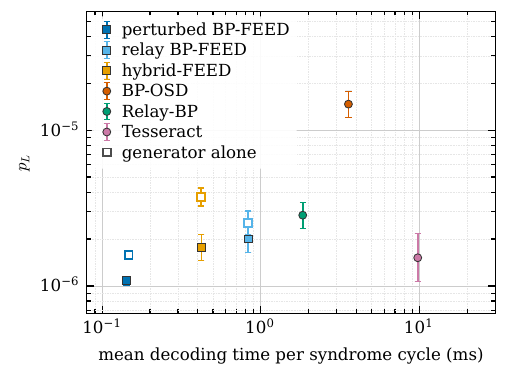}
\caption{Logical error rate $p_L$ per syndrome cycle and logical qubit against the mean decoding time per syndrome cycle on the gross code at $p=0.3\%$, for the generators of the feed package alone (hollow) and followed by FEED (filled), and for the other decoders of Fig.~\ref{fig:compare}.}
\label{fig:generators}
\end{figure}

\subsection{FEED as an extension}
\label{sec:othergen}

We test FEED with the three generators of the feed package~\cite{FEEDcode}, which give three decoders:
\begin{itemize}[nosep,leftmargin=1em]
\item Perturbed BP-FEED, with the perturbed BP generator of Sec.~\ref{sec:decoder}.
\item Relay BP-FEED, whose generator is Relay-BP~\cite{Muller2025}, keeping every distinct solution its legs reach rather than only the cheapest.
\item Hybrid-FEED, whose generator runs a few short Relay-BP legs and then OSD on those that do not converge.
\end{itemize}
On the gross code at $p=0.3\%$, we compare each decoder with its generator alone, which applies no greedy descent and returns its cheapest candidate (Fig.~\ref{fig:generators}).
In all three, FEED lowers $p_L$ by a factor of 1.5 for perturbed BP, 1.3 for Relay-BP and 2.1 for the hybrid, and changes the decoding time by less than 4\%.\footnote{Perturbed BP-FEED is even faster than its generator alone, since its runs vote after the greedy descent (Algorithm~\ref{alg:decoder}) and so agree sooner.}

\section{Summary and discussion}
\label{sec:discussion}

We have introduced FEED, a post-processor that chooses among the candidates for a given syndrome by the estimated free energy of their classes rather than by the energy of a single configuration.
It needs only the detector error model and the candidates, so its generator can be any decoder that proposes many fault configurations quickly, such as variants of BP-OSD and Relay-BP, or neural-network decoders that output configurations~\cite{Panteleev2021,Roffe2020,Muller2025,Bausch2024,Gu2026,Hu2026}.
It lowers the logical error rate of every generator we tested, at little cost in decoding time.
With perturbed BP as the generator, it gives perturbed BP-FEED, which has the lowest logical error rate of the decoders we compared on the $[[144,12,12]]$ and $[[288,12,18]]$ bivariate bicycle codes and decodes faster than BP-OSD, Relay-BP and Tesseract.

These gains rest on one guiding principle, that practical decoding is a low-temperature problem.
The effective temperature $T_{\mathrm{eff}}=1/\ln[(1-p)/p]$ falls with the physical error rate $p$, and at a few tenths of a percent it is already small compared with the energy of one fault.
Studies of the statistical-mechanics model have mostly addressed its phase transition, which sets the threshold~\cite{Dennis2002}, whereas a practical decoder operates well below the threshold, in the ordered phase.
There the free energy of a class is governed by its lowest configuration and the low-lying fluctuations around it.
This is why the saddle-point approximation, familiar from many-body physics, works here, and why it pays to lower every candidate to the bottom of its valley.
As hardware improves and $p$ decreases, the temperature falls further and the saddle-point approximation becomes more accurate, bringing FEED closer to optimal decoding.

FEED can only choose among the classes that its candidates reach, so how much it gains depends on how often the generator reaches the correct class.
On the gross code at $p=0.3\%$, the correct class is missing from the candidates in 83 of the 101 failures with Relay-BP as the generator and in 52 of the 104 failures with the hybrid of Relay-BP and OSD.
With perturbed BP, it is missing in 77 of 105 failures on the $[[288,12,18]]$ code at $p=0.6\%$.
On the gross code at $p=0.2\%$, BP itself converges to a wrong class in 29 of the 100 failures of perturbed BP-FEED.
We expect generators designed for FEED, which spread their candidates over more classes, to remove many of these failures.

FEED could process its candidates and classes in parallel on GPUs or FPGAs, a step toward real-time decoding.
Nothing in its construction is specific to bivariate bicycle codes, since any circuit described by a detector error model has such an energy landscape.
We leave other codes and noise models to future work.

\begin{acknowledgments}
We thank Hong-Ye Hu for helpful discussions.
This work was supported by the National Natural Science Foundation of China under Grant No.~12575022, the Scientific Research Innovation Capability Support Project for Young Faculty under Grant No.~ZY2025157, the Shanghai Committee of Science and Technology under Grant No.~25LZ2600800, and the Tsinghua Dushi Program.
\end{acknowledgments}

\textit{Note added.}---While completing this manuscript, we became aware of independent work by Agia on the surface code~\cite{Agia2026}, which also adopts a saddle-point approach to estimating free energy differences between logical classes.
It uses integer programming to find a minimum-weight partition of the triggered detectors, with block weights obtained from a cluster expansion, and sums over local rearrangements of this partition.
FEED works directly in the space of fault configurations, locating the dominant saddle point of each class that contains a candidate and summing over local fluctuations generated by flipping DEM stabilizers.

\section*{Data availability}
The feed package, version 0.1.0, is available under the MIT license at \url{https://github.com/fault-intolerant/feed}~\cite{FEEDcode}.
The data behind the figures and tables are available on Zenodo at \url{https://doi.org/10.5281/zenodo.25441305}.

\appendix

\section{Proof of Proposition~\ref{prop:span}}
\label{app:span}

We show that $\SDEM^{(3)}$ already spans $\SDEM$, in three steps.
The CNOTs give DEM stabilizers of weight three.
Adding them moves any element of $\SDEM$ forward in time, until only $X$ errors on the data qubits at the end of the last noisy cycle remain, and these must form a product of $X$ checks.
Each $X$ check is itself a sum of such DEM stabilizers.
The detectors of the $Z$ checks and the logical $Z$ observables respond only to the $X$ part of a fault, so we treat every fault as a set of $X$ errors.
We call two faults equivalent, $f\sim g$, if they trigger the same detectors and flip the same observables.
The DEM merges equivalent faults into one mechanism and omits those without any effect.

\emph{DEM stabilizers from CNOTs.} 
A CNOT copies an $X$ error from its control $c$ to its target $t$.
An $X$ error just before the gate is therefore equivalent to errors $X'$ just after it,
\begin{equation}
  X_c\sim X'_c+X'_t , \qquad X_t\sim X'_t .
  \label{eq:cnot}
\end{equation}
The noise after the CNOT contains $X'_c$, $X'_t$ and $X'_c+X'_t\sim X_c$, so all three errors are mechanisms of the DEM, and their sum
\begin{equation*}
  X_c+X'_c+X'_t\in\SDEM
\end{equation*}
is a DEM stabilizer of weight three.
If one of them has no effect, as at the first and last CNOT of an $X$ check, the other two are the same mechanism and the sum vanishes.
Let $W\subseteq\SDEM$ be the span of these DEM stabilizers over all CNOTs.
It remains to show that $W=\SDEM$.

\emph{Moving errors forward.} 
Every mechanism is a single $X$ error before or after a CNOT, a measurement error being an $X$ error on the ancilla.
By adding elements of $W$, we can move each of them past the next CNOT on its qubit, as in Eq.~\eqref{eq:cnot}.
We repeat this until the errors reach a measurement or the end of the last noisy cycle.
Errors on the ancilla of an $X$ check then have no effect, since it is measured in the $X$ basis.
Adding elements of $W$ thus turns any element of $\SDEM$ into a sum of measurement errors of $Z$ checks and $X$ errors on data qubits at the end of the last noisy cycle.

\emph{What remains.} 
Since $W\subseteq\SDEM$, this sum still lies in $\SDEM$, that is, it triggers no detector and flips no observable.
The detectors of a $Z$ check compare its consecutive outcomes, starting from the first, so by induction over the cycles no outcome is flipped and the sum contains no measurement error.
What remains is an $X$ error on the data qubits that commutes with all $Z$ checks and all logical $Z$ operators, hence a product of $X$ checks.

\begin{figure}[t]
\centering
\includegraphics[width=\columnwidth]{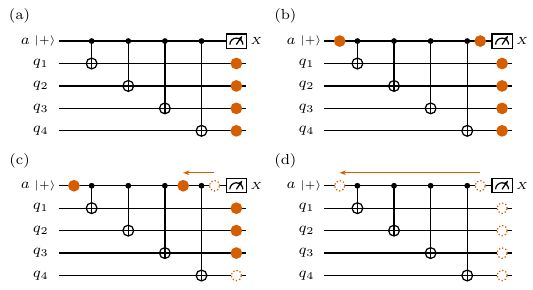}
\caption{Removing an $X$ check with DEM stabilizers of weight three, for a check on four data qubits; only its own CNOTs are drawn.
Filled circles are $X$ errors, dotted circles removed ones.
(a) The $X$ check at the end of the cycle.
(b) Two $X$ errors added on its ancilla $a$, which have no effect.
(c) Moving the later one backward past a CNOT cancels the error on the data qubit.
(d) It finally meets the earlier one, and no error is left.}
\label{fig:xcheck}
\end{figure}

\emph{$X$ checks.} 
Finally, we show that each $X$ check, applied at the end of the last noisy cycle, lies in $W$.
In that cycle, its ancilla $a$ is prepared in $\ket{+}$, controls one CNOT on each data qubit of the check, and is measured in the $X$ basis.
We start from the $X$ check, an $X$ error on each of its data qubits at the end of the cycle [Fig.~\ref{fig:xcheck}(a)], and remove these errors by adding elements of $W$.
Two more $X$ errors on $a$, before the first CNOT and after the last, have no effect [Fig.~\ref{fig:xcheck}(b)].
Moving the last one backward past a CNOT by Eq.~\eqref{eq:cnot} cancels the error on its data qubit [Fig.~\ref{fig:xcheck}(c)];
after all CNOTs, it meets the first one and nothing is left [Fig.~\ref{fig:xcheck}(d)].
On their way between these CNOTs and the end of the cycle, the errors on the data qubits pass CNOTs of $Z$ checks and copy onto their ancillas, but since the circuit measures the commuting $X$ and $Z$ checks correctly, each ancilla receives an even number of them, which cancel at its measurement.
Hence the check lies in $W$, and $W=\SDEM$.

\begin{table}[t]
\caption{Failures and mean decoding time, relative to the default, when one setting is changed:
on the samples of Table~\ref{tab:ablation} for the $[[144,12,12]]$ code at $p=0.3\%$, and on 30720 samples for the $[[288,12,18]]$ code at $p=0.6\%$.}
\label{tab:sensitivity}
\begin{ruledtabular}
\begin{tabular}{lrrrr}
 & \multicolumn{2}{c}{$[[144,12,12]]$} & \multicolumn{2}{c}{$[[288,12,18]]$} \\
 & Failures & Time & Failures & Time \\
\hline
Default & 936 & 1.00 & 1612 & 1.00 \\
\hline
$R=8$ & 1000 & 0.97 & 2729 & 0.49 \\
$R=16$ & 945 & 1.00 & 2095 & 0.73 \\
$R=64$ & 933 & 1.00 & 1271 & 1.45 \\
$M=1$ & 1020 & 0.99 & 1730 & 0.92 \\
$M=4$ & 964 & 0.99 & 1674 & 0.94 \\
$M=24$ & 926 & 1.02 & 1576 & 1.14 \\
$v=2$ & 1481 & 0.62 & 1960 & 0.38 \\
$v=4$ & 1043 & 0.83 & 1659 & 0.66 \\
$v=16$ & 925 & 1.04 & 1608 & 1.45 \\
$\Delta=2\,T_{\mathrm{eff}}$ & 956 & 1.00 & 1774 & 0.98 \\
$\Delta=4\,T_{\mathrm{eff}}$ & 937 & 1.00 & 1704 & 0.98 \\
$\Delta=15\,T_{\mathrm{eff}}$ & 936 & 1.00 & 1519 & 1.08 \\
Without $\Delta$ & 936 & 1.01 & 1450 & 1.37 \\
$E_{\rm cut}=2\,T_{\mathrm{eff}}$ & 950 & 1.00 & 1619 & 1.01 \\
Without $E_{\rm cut}$ & 935 & 1.00 & 1612 & 1.14 \\
\end{tabular}
\end{ruledtabular}
\end{table}

\section{Implementation of perturbed BP-FEED}
\label{app:thresholds}

\emph{Settings.} 
The generator makes at most $R=32$ runs, keeps $M=12$ OSD candidates per run and stops at $v=8$ votes.
The runs also stop after the sixth if all six agree on the class and at least two of them reach the lowest energy.
FEED skips the local entropy when one class leads by more than $\Delta=7.5\,T_{\mathrm{eff}}$, and otherwise compares the classes whose saddle-point energies lie within $E_{\rm cut}=10\,T_{\mathrm{eff}}$ of the lowest.
The first run is serial min-sum BP with scaling factor 0.85 and at most 25 iterations.
Each restart takes at most 15 iterations in a random column order and multiplies each prior weight $\ln[(1-p_j)/p_j]$ by $e^{\sigma z}$ with $z$ standard normal, cycling through the pairs (scaling factor, $\sigma$) $=(0.7,0.1)$, $(0.8,0.1)$ and $(0.8,0.2)$.
OSD is a combination sweep of order 60~\cite{Roffe2020} that keeps the $M$ cheapest words. 
The best-first search of FEED expands the configurations within $4.2\,T_{\mathrm{eff}}$ of $E_\ell$ and sums over those within $6.5\,T_{\mathrm{eff}}$, starting from at most 16 lowered candidates of the class.
These are the default settings of version 0.1.0 of the feed package~\cite{FEEDcode}.
We chose these values empirically and keep them fixed for all codes and physical error rates, with one exception.
On the $[[72,12,6]]$ code alone, where BP often converges to a wrong class, the generator adds the output of a converged run to its candidates instead of returning it, and uses $v=2$ if the first run converges.

\emph{Sensitivity.} 
To test these choices, we change one setting at a time and decode the same samples again (Table~\ref{tab:sensitivity}).
On the gross code at $p=0.3\%$, the defaults suffice.
On the $[[288,12,18]]$ code at $p=0.6\%$, the defaults trade accuracy for speed.
Setting $R=64$ removes 21\% of the failures at 45\% more decoding time, and dropping the rule on $\Delta$ removes 10\% at 37\% more.

\section{Settings of the comparison}
\label{app:baselines}

\begin{table}[t]
\caption{Failures and mean decoding time per syndrome cycle of BP-OSD with min-sum BP and adaptive scaling, on the same 192512 samples of the gross code at $p=0.3\%$.
The first row is the setting of Fig.~\ref{fig:compare}.}
\label{tab:bposd}
\begin{ruledtabular}
\begin{tabular}{lrrrr}
Updates & Iterations & OSD order & Failures & Time (ms) \\
\hline
Parallel & $10^4$ & 60 & 379 & 3.56 \\
Parallel & $10^4$ & 7 & 405 & 3.51 \\
\hline
Serial & $10^4$ & 60 & 346 & 9.21 \\
Serial & 3000 & 60 & 404 & 4.07 \\
Serial & 1000 & 60 & 445 & 2.20 \\
Serial & 300 & 60 & 461 & 1.42 \\
Serial & 100 & 60 & 514 & 1.23 \\
\end{tabular}
\end{ruledtabular}
\end{table}

The other decoders of Sec.~\ref{sec:compare} use the following settings:
\begin{itemize}[nosep,leftmargin=1em]
\item BP-OSD: min-sum BP with adaptive scaling and parallel updates for at most $10^4$ iterations as in Ref.~\cite{Bravyi2024}, then OSD with a combination sweep of order 60 (Table~\ref{tab:bposd}).
\item Relay-BP: a first leg of 80 iterations with memory strength 0.125, then legs of 60 iterations with memory strengths drawn uniformly from an interval, stopping after five solutions (Relay-BP-5) or 601 legs~\cite{Muller2025}.
That reference gives the interval for the two larger codes;
for the $[[72,12,6]]$ code, we obtain $[-0.25,0.35]$ by the scan described there.
\item Tesseract: beam 15, 16 detector orderings and a priority queue of at most $2\times10^5$~\cite{Beni2025}.
\end{itemize}
A Relay-BP run without a solution and a Tesseract run without a valid correction count as failures.
They use the packages ldpc 2.4.1~\cite{Roffe2020}, relay-bp 0.2.2~\cite{Muller2025} and tesseract-decoder 0.1.1.dev20261117~\cite{Beni2025}.

We chose the OSD order and the BP schedule of BP-OSD by a scan on 192512 samples of the gross code at $p=0.3\%$ (Table~\ref{tab:bposd}).
Raising the OSD order from 7 to 60 removes 6\% of the failures at 1.5\% more time.
Serial updates fail 7\% to 36\% more often than our setting with at most 3000 iterations; 
with $10^4$, they fail 9\% less often, a difference that is not significant, but take 2.6 times longer.

Samples are drawn by Stim~\cite{Gidney2021} from fixed seeds.
Each decoder runs on a point until it has 100 failures, or 1000 on the $[[72,12,6]]$ code.
For Fig.~\ref{fig:cascade}, perturbed BP-FEED runs until about 100 failures, between 94 and 116, on up to $1.9\times10^{8}$ samples.
For Tesseract, we stop at 30 and 300, and for perturbed BP-FEED on the $[[288,12,18]]$ code at $p=0.4\%$, at 30.
Tesseract is not run on the gross code at $p=0.2\%$, due to its low sampling efficiency.
We time every decoder on the first $10^4$ samples of a point, or on fewer where a decoder is slow.

\bibliography{references}

\end{document}